\documentclass[11pt,a4paper]{article}

\usepackage[a4paper,top=2.2cm,bottom=2.0cm,left=2.3cm,right=2.3cm,headsep=0.5cm]{geometry}
\usepackage[sort]{natbib}
\usepackage{hyperref}
\usepackage{graphicx}

\begin{document}

{\Large The role of cm-scale mixing for very fast cloud microphysical reactions}\\[0.5cm]
Wiebke Frey$^a$, Silvio Schmalfu\ss$^b$, Dennis Niedermeier$^b$\\[0.2cm]
$^a$Meteorology and Air Quality Group, Wageningen University, 6708 PB Wageningen, the Netherlands, $^b$Leibniz Institute for Tropospheric Research (TROPOS), Permoserstra{\ss}e 15, 04318 Leipzig, Germany\\
To whom correspondence should be addressed. E-mail: wiebke.frey@wur.nl\\

\begin{abstract}
Mixing in clouds and at their edges is driven by large and small eddies, spanning sizes from several hundred meters to millimeters. This mixing leads to a change in the cloud microphysical properties. To better understand how cloud droplets react to small scale (cm) mixing, we use a turbulent moist air wind tunnel. We observe a clear change in the size distributions already in less than one second. Increasing shear, which introduces additional turbulence, shows no effect on the size distributions within the observed short time scales. While the observed response of the droplets happens on a shorter time than what the classical phase relaxation and evaporation time scales would suggest, using a saturation fluctuation aware phase relaxation time results in significantly shorter times that correspond better to the observed behaviour of the size distributions. This suggests that mixing on the smallest scales (cm down to Kolmogorov scale) should not be neglected in analysis of field observations and model simulations that do not resolve these scales. Therefore, our results suggest that turbulent mixing and cloud microphysics should be treated as a coupled system, and the small length and time scales play an important role.
\end{abstract}

\subsection*{Significance}To better understand cloud development at their edges, where cloud free and cloudy air mix, a deeper knowledge of the spatial scales of mixing and of the time scales that cloud droplets need to react to a mixing event is needed. Using a turbulent wind tunnel we find that cloud droplets show a reaction within a split second while mixing is still progressing. This fast microphysical reaction is triggered by small eddies (order of centimeters), showing that these should not be neglected in studies of entrainment and mixing in clouds. Therefore, our results suggest that turbulent mixing and cloud microphysics should be treated as a coupled system in model parametrisations, as the small scale eddies remain unresolved even in high resolution models.

\section{Introduction}
Clouds interact with their environment on a large range of scales, with turbulence being one important factor acting on scales from parts of millimeters to hundreds of meters \cite[see, e.g.][]{Bodenschatz2010}. Turbulence drives mixing, e.g. at the cloud edges where ambient air is introduced into the cloud, which has different properties than the in-cloud air. Mostly, subsaturated air is entrained and thus, water droplets start evaporating during the mixing event. This changes the cloud particle size distributions and the clouds' radiative properties subsequently. There are various scales on which these mixing events happen, depending on the size of the eddy that entrains the air and causes the mixing. Observations have reported different length scales in this regard, from penetration depths of roughly 10\,m \cite{Gerber2008} to several 100\,m \cite{Raga1990}. This translates to typical mixing times between 10\,s and 250\,s \cite{Gerber2008,Desai2021}. In addition, eddies do not act separately, but eddies of various sizes can act simultaneously in one location \cite{Lehmann2009}. Cloud microphysics respond to the changed (mixed) conditions at their own time scales. Commonly used time scales in this regard are the evaporation time, which is needed to completely evaporate a cloud droplet or the phase relaxation time, which describes the e-folding time needed for the system to arrive at saturation following the evaporation (or growth) of droplets. Chamber measurements have reported phase relaxation times varying from 1\,s to 1\,min for high to low droplet number concentrations \cite{Chandrakar2016}, while in situ observations of marine stratocumulus and shallow cumulus have shown phase relaxation and evaporation times predominantly in the range of 1\,--\,10\,s \cite{Lehmann2009,Desai2021}. Here, the evaporation times were mostly smaller than the phase relaxation times in the marine stratocumulus and larger in the shallow cumulus observations, respectively.\\
The relation of mixing times to microphysical reaction times is often used to infer specific mixing scenarios: the scenario where mixing is fast compared to the microphysical reaction, leading to a shift of the droplet size distributions to smaller sizes, is termed homogeneous, whereas the scenario where the microphysics is fast compared to the mixing, leading to complete evaporation of some droplets and therefore a drop in number concentration, while sizes stay the same, is termed (extreme) inhomogeneous \cite[see e.g.][for a more detailed discussion of the classical concepts]{Korolev2016}. More recently, the applicability of these scenarios however is questioned, e.g. when small scale signatures are averaged out over larger scales \cite[see discussion about local versus global mixing in][]{Yeom2023} or by the identification of a further mixing scenario, namely the narrowing mixing \cite{Lim2023}. Also, mixing assumptions in model parameterisations may lead to unrealistic size distribution widths, pointing out the need to consider all scales down to the millimeter scale for a realistic prediction of size distribution evolution \cite{Lim2023}.\\
Small scale fluctuations, for instance in relative humidity, have important consequences for microphysical processes like deliquescence \cite{Niedermeier2025}, aerosol activation \cite{Kulmala1997,Prabhakaran2020}, and droplet growth \cite{Grabowski2013,Kostinski2005,Chandrakar2021,Saito2019}. While larger eddies can be simulated explicitly in Large Eddy Simulations (LES), smaller eddies and the mixing events they introduce remain unresolved and need to be treated in subgrid schemes \cite{Morrison2020}. Difficulties of parameterisations to correctly represent size distribution broadening and the knowledge gaps around associated mechanisms \cite[][see for instance their section 3.1]{Morrison2020} show the need for a better understanding of the microphysical reaction to small scale mixing. \\
The question arises which eddies play a more important role in driving the microphysical response, or in turn, on which eddy size should observations and model simulations focus? As discussed above, fluctuations in supersaturation have been observed to be important for microphysical processes \cite{Grabowski2013,Kostinski2005,Prabhakaran2020,Chandrakar2021,Niedermeier2025}, and it has been noted that the smallest scales governing those fluctuations reach down to the Kolmogorov scale \cite{Grabowski2013}. Therefore, in this study, we will focus on observations of cloud droplet size distributions experiencing small scale mixing events (eddy sizes of a few centimetres), showing that they already cause a microphysical reaction within a short time and thus, cannot be neglected. 

\section{Results}
Experiments for this study were performed in the Turbulent Leipzig Aerosol Cloud Interaction Simulator (LACIS-T) \cite{Niedermeier2020}, see the Materials and Methods section for further description. 
\subsection{Droplet size distributions and statistics}
Droplet size distributions were measured at 5 positions in the vertical, one as close as possible to the position of the droplet injection, and four more at increasing distance downstream the droplet source. 
\begin{figure}%[tbhp]
\centering
\includegraphics[width=.9\linewidth]{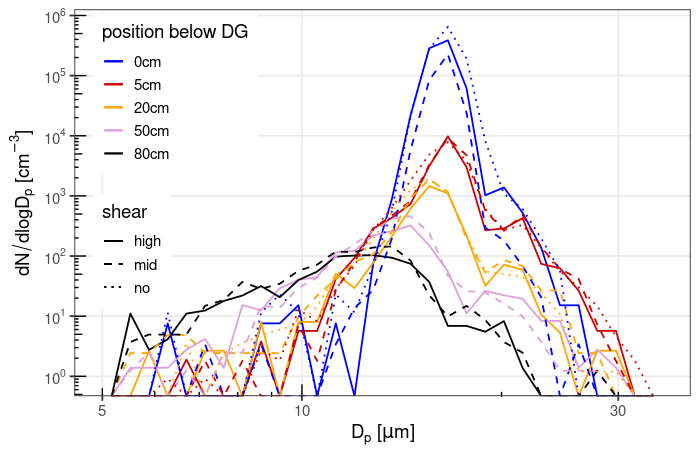}
\caption{Observed size distributions, colours indicate the position below the droplet generator, line style represents the shear conditions.}
\label{fig_SDcomp}
\end{figure}
The observations in Fig.\,\ref{fig_SDcomp} show a clear change in the size distributions when moving downstream the droplet generator (the different measurement levels are indicated by colour and shear settings by line stroke). An increasing distance to the droplet generator corresponds to an increasing residence time of the droplets in the air stream. Peak sizes decrease when moving downstream, additionally, a broadening of the size distributions is visible. This is partially caused by droplet evaporation (broadening towards smaller sizes), but also an increase in droplet size on the upper levels can be noticed. As the air is generally subsaturated (mean relative humidity of 70-75\%), the broadening towards larger sizes close to the droplet generator can possibly be attributed to collision and coalescence, caused by a combination of high droplet numbers close to the droplet generator and additional turbulence from the droplet generator head geometry. It is noteworthy that the changes in the size distributions happen on very short time scales, as the residence times of the particles in the stream are very short (mostly below 1s). The experiments with different flow settings (no shear/mid shear/high shear) do not have any visible impact on the size distributions, though turbulence increases when adding shear. For instance, turbulent kinetic energy (TKE) increases by a factor of 5 to 6.5 going from the no shear to high shear case. Eddy dissipation rate increases by a factor of 3.8 (on the upper levels) to 9.1 (on the lowest measurement level), respectively \cite[cf. Fig.\,7 in][for numbers]{Frey2026}. \\
\begin{figure}%[tbhp]
\centering
\includegraphics[width=.95\linewidth]{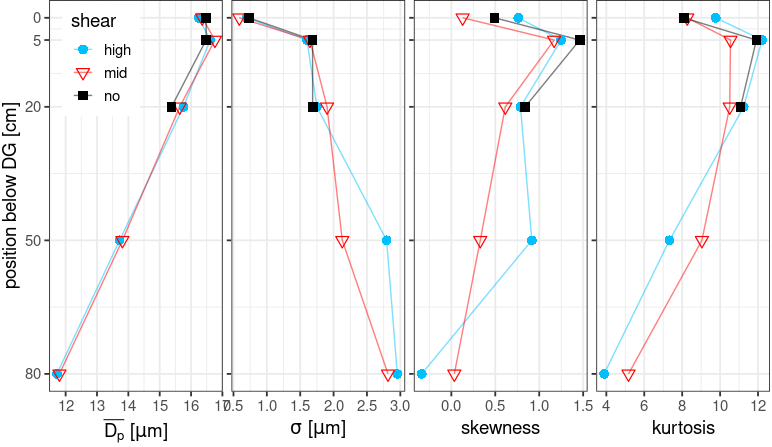}
\caption{Statistical moments of the measured size distributions versus measurement position below the droplet generator, from left to right: mean diameter, standard deviation, skewness, and kurtosis. Different markers denote the different shear settings. Note that no data are available for the no shear case at 50\,cm and 80\,cm below droplet injection. To avoid an influence of outliers, for the calculation of the moments shown in this figure, only droplets with sizes smaller than 35$\mu m$ have been considered.}
\label{fig_SDstats}
\end{figure}
\noindent
The moments of the size distributions corroborate the changing droplet characteristics (Fig.\,\ref{fig_SDstats}): The mean droplet size $\overline{D_p}$ decreases (same for median and peak sizes) from 5\,cm below the droplet generator to further downstream. The slight increase in size between 0\,cm and 5\,cm is probably mainly caused by collision and coalescence as described above. At the same time, the standard deviation $\sigma$ (as a measure of size distribution width) generally increases with increasing distance from the droplet generator, thus showing an increasing spread of droplet sizes, i.e. indicating a microphysical reaction to the flow field. This behaviour of mean droplet size and $\sigma$ can be seen as sign for homogeneous mixing \cite[see e.g.][]{Pinsky2016a}. Skewness and kurtosis decrease below 5\,cm, together with the increasing spread it means that the tail towards the small sizes changes more, i.e. evaporation and thus shrinking of droplets is dominating. At the same time, the relative amount of droplets with sizes around the peak size decreases and relatively more droplets are found in the tails. Between 0\,cm and 5\,cm  we believe that the droplet generator geometry and operation introduce some extra turbulence, thus we do not focus on the first 5\,cm of the measurements in the following. 
\subsection{Time scale analysis}
\begin{figure}%[tbhp]
\centering
\includegraphics[width=.9\linewidth]{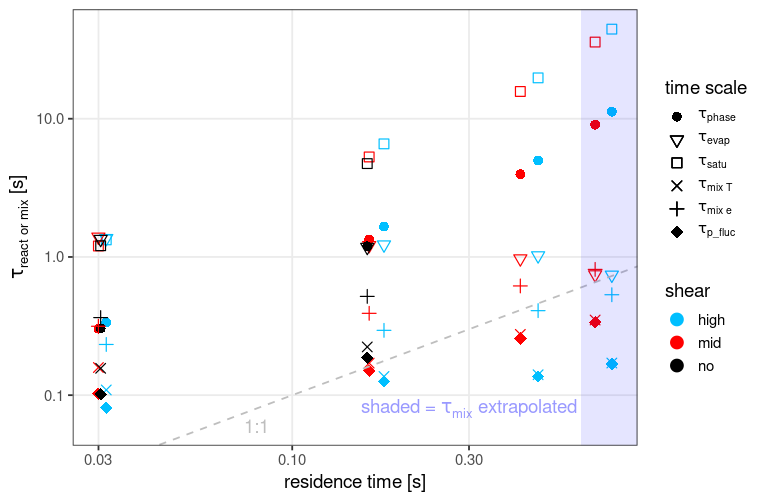}
\caption{Microphysical reaction and turbulent mixing time scales versus the residence time of droplets in the wind tunnel (roughly corresponding to the measurement position). Different markers indicate the time scales: filled circle denotes the phase relaxation time, open triangle the evaporation time scale, open square for saturation time scale, 'x' and '+' denote the turbulent mixing time scales based on Taylor microscale and integral length, respectively.}
\label{fig_timescales}
\end{figure}

To gain a better insight on the influence of the droplets' residence times in the air stream, Figure\,\ref{fig_timescales} explores different microphysical reaction and turbulent mixing time scales and how they evolve with the droplets' residence times. For the microphysical reaction time scales, we chose the evaporation time $\tau_{evap}$, phase relaxation time $\tau_{phase}$, and to include information on the saturation state of the system, the saturation time scale $\tau_{satu}$. The turbulent mixing time scales we base on a) the Taylor microscale ($\tau_{mix\ T}$) and b) eddy integral length ($\tau_{mix\ e}$). The equations for all time scales are provided in Section Materials and Methods\,\ref{sec_equations}. To a large part the time scales remain larger than the actual residence time of the droplets in the wind tunnel (cf. dashed 1:1 line in the figure): The phase relaxation and saturation times are always longer than the residence times, the evaporation time approaches the residence time for those droplets observed on the lowest level downstream (i.e. longest residence time observed). The mixing times at the measurement positions closer to the droplet generator are longer than the residence time of droplets at these positions and drop below the residence time further downstream. One can conclude that the microphysical reaction is not finished in most cases, and full mixing occurred only in some cases. In general, the mixing times are shorter than the microphysical reaction times, pointing towards a homogeneous mixing scenario. Both mixing time scales are affected by shear, i.e. a regression line through the points would have a different slope for each shear setting. This is not the case for the microphysical reaction time scales, for which irrespective of shear, all measurements line up on the same regression line for the respective time scale. It seems logical at first, since the microphysical time scales are calculated without any information on shear (or turbulence), while the mixing time scales contain this information in terms of eddy dissipation rate. On the other hand, the measurements took place in conditions with different shear, thus the shear could have impacted the microphysical reaction. However, also the size distributions do not show an impact of the shear. Possibly, the mixing is in any shear case fast enough (even though partially not completed) to provide basically the same thermodynamic conditions to the droplets in all shear cases, thus the microphysical reaction is the same and only dependent on (droplets' residence) time. Or it suggests that in the process of mixing and reaction to it the strength of turbulence does not play an immediate role, but it triggers the mixing and defines the length of the mixing event. The picture might change for residence times that are longer than the reaction times.
The evaporation time scale and the phase relaxation time scales show an opposite behaviour, while the former decreases with increasing residence time, the latter increases. Such contradicting behaviour has also been found in observations of stratocumulus clouds \cite{Desai2021}, which led to the introduction of an adjusted evaporation time scale. If we follow that approach, our evaporation times would increase, which contradicts the observed signal. Finally, we calculate one additional time scale ($\tau_{p\_fluc}$) that couples the saturation fluctuations to the phase relaxation time (see Eqs.\,\ref{eq_dSdt} and \ref{eq_tau_pfluc}, denoted by filled diamonds in Fig.\,\ref{fig_timescales}), here using the mixing time scale based on the Taylor microscale. This results in shorter time scales, which drop below the residence times when going downstream, while simultaneously approaching the mixing time scale. This would imply an intermediate mixing scenario (between homogeneous and inhomogeneous).\\
As Fig.\,\ref{fig_SDcomp} and Fig.\,\ref{fig_timescales} show, a microphysical reaction is clearly distinguishable at times before the classical reaction time scales are reached, and thus, better represented by the fluctuation aware phase relaxation time $\tau_{p\_fluc}$. While the shift in the size distributions at 5\,cm below the droplet generator might to a large part be caused by dilution (thus not necessarily microphysical reaction), the measurements at 20\,cm below droplet generator, which correspond to residence times of less than 0.2\,s, show clear signs of evaporation and thus, a quick microphysical reaction. 

\section{Discussion}
\begin{figure}%[tbhp]
\centering
\includegraphics[width=.85\linewidth]{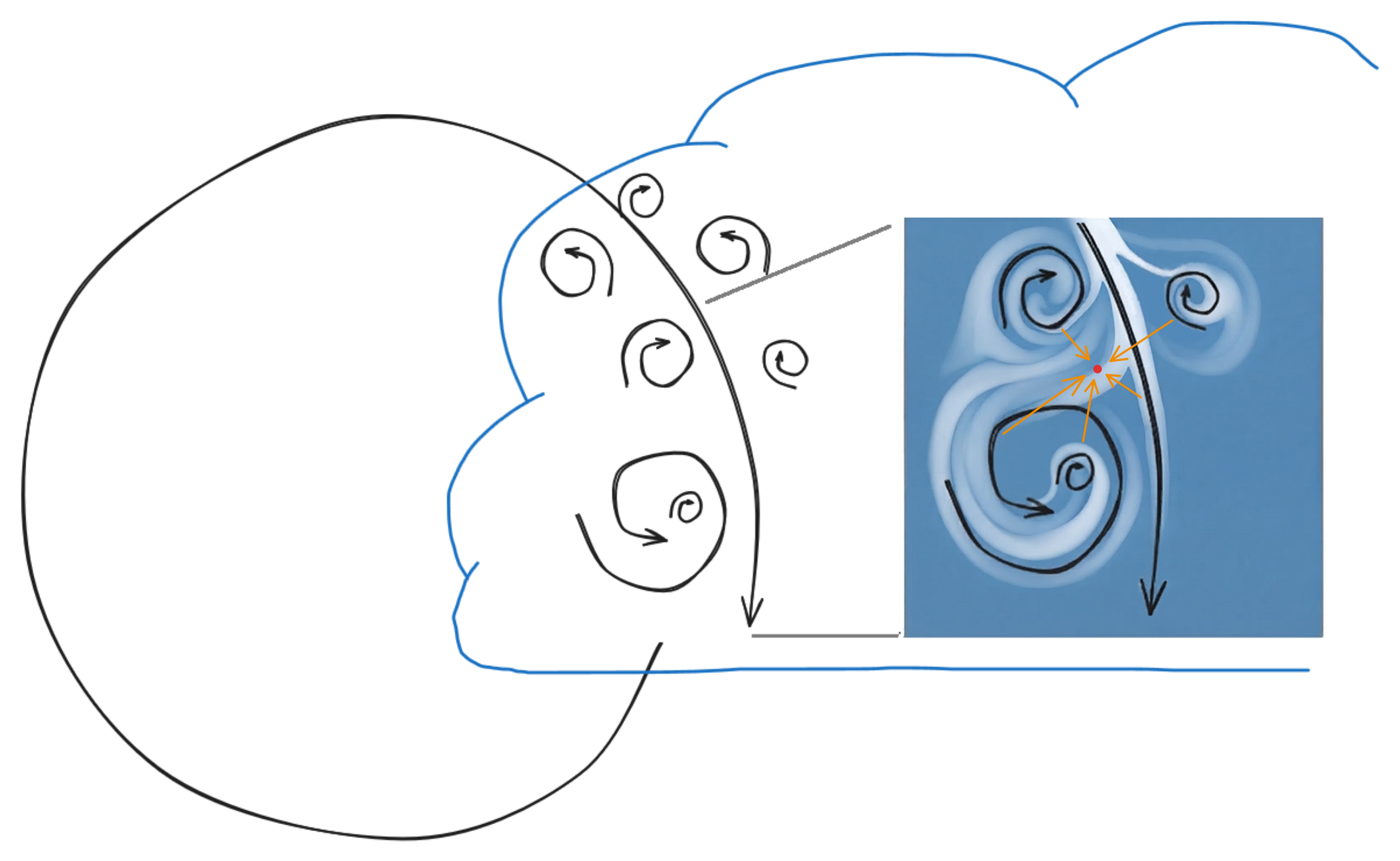} 
\caption{Sketch of eddies with different sizes (black swirls) that are active near the cloud edge. The blue shading in the inset indicates how the eddies can change the humidity field within the cloud. Orange arrows indicate a possible impact of a mixing event triggered by the respective eddy, acting on a population of droplets (indicated by the red filled circle). See text for full discussion.}
\label{fig_eddies}
\end{figure}

Here, we studied the impact of small scale mixing (centimeter scale) on cloud droplet size distributions and their reaction to the mixing. Our experiments show that the cloud droplets react very fast to changes in their environment, in this case the droplets evaporate due to subsaturated conditions. Their reaction happens within fractions of a second, which is less than the classical microphysical reaction time scales ($\tau_{phase}$ and $\tau_{evap}$) would suggest. Adjusting the evaporation time scale similar to \cite{Desai2021} to consider the local saturation state ($\tau_{satu}$) increases the evaporation times in our cases, as it increases the entrained relative humidity, which opposes the signatures we observe even more. The classical phase relaxation and evaporation times from our measurements are, however, comparable to those found in observations of marine stratocumulus and shallow cumulus \cite{Lehmann2009,Desai2021}, while our mixing time scales are much smaller due to the small cm-scale eddies. The ability of observing short residence times in LACIS-T allows us to see that the effects of (ongoing) evaporation are immediately visible (at times long before evaporation time scale is reached). The phase relaxation times could be seen as the maximum time that droplets can evaporate - conceptually, when phase relaxation time is reached, the system arrived at a quasi-steady saturation and is thus hampering evaporation. This coupled nature of evaporation and phase relaxation times has been shown in \cite{Lehmann2009}, who combined these into a single reaction time scale. As the residence times of droplets in our measurements are shorter than the phase relaxation time, it means that they continue to evaporate beyond the point of measurement (i.e. further downstream), and therefore, microphysical reaction to the mixing is still ongoing. Thus, the classical phase relaxation time might not be an appropriate time scale to interpret our results. In reality however, continuously new eddies of various scales are introduced leading to further mixing and the phase relaxation time needs to be recalculated (the `mixing clock' starts again at 0\,s when a new eddy arrives). Several eddies (of different sizes) can influence a droplet population at the same time and therefore, it is difficult to use a single reaction time scale (as in \cite{Lehmann2009}) as it does not resolve these continuous mixing events.\\
This idea is sketched in Figure\,\ref{fig_eddies}, which shows a cloud edge where several differently sized eddies (black swirls) are in action. The inset sketches a cloud droplet (red circle) which stands here representative for a cloud droplet population as observed within one time step of an in-situ aircraft observation. The blue shading sketches the change in the humidity field caused by mixing from the individual eddies. The larger eddies could be conceived to be responsible for the large scale inmixing/entrainment of environmental conditions, whereas the smaller eddies are responsible to distribute these conditions within the cloud. Each of these differently sized eddies influences the droplet population, indicated by the orange arrows. It is impossible to distinguish which part of the microphysical reaction in the droplet population is triggered by which eddy. Instead any change in the background fields that lead to a gradient in local supersaturation will lead to a microphysical reaction. And the observed microphysical reaction is a result of all the mixing events caused by all these eddies combined. Thus, instead of considering one mixing time scale for analysing the type of mixing (homogeneous versus inhomogeneous), a spectrum of mixing time scales would be needed. Considering only one mixing time scale might lead to different interpretations of the mixing at the same time and place: If only the large eddy mixing time is considered, the microphysical reaction time could be faster and mixing might seem inhomogeneous, while if the small eddy mixing time is used, mixing might seem homogeneous. This is in line with the transition length scale as introduced by \cite{Lehmann2009}, where eddies with scales larger the transition length scale cause inhomogeneous mixing, and smaller eddies mix homogeneously. Therefore, seemingly contradicting results in terms of mixing scenarios \cite[as for instance found in][]{Yum2015,Desai2021} might be an artefact of the chosen (different) length and time scales used.\\
Another important aspect is the contribution of the small scale eddies and corresponding small scale fluctuations: Humidity fluctuations have been found to be important for microphysical processes, both in theory/simulations \cite{Kulmala1997,Kostinski2005,Saito2019,Chandrakar2021} \cite[also see][and references therein]{Grabowski2013} and in controlled laboratory measurements \cite{Prabhakaran2020,Niedermeier2025}. While these studies show the importance of fluctuations for droplet growth, it seems intuitive that they will be equally important when looking at evaporation. In fact, this raises the question whether the microphysical reaction time scales should account for any turbulence properties, which they currently do not, as turbulence can induce additional humidity fluctuations.\\ 
In an attempt to include fluctuations as a parameter that provides information on the turbulent state of the system into the reaction time scale, we revisited the derivation of phase relaxation time. First, including the updraft speed (for LACIS-T we translate this to the wind tunnel flow speed, see Eq.\,\ref{eq_tau_phase_prec}) as a hook for velocity fluctuations following Korolev and Mazin \cite[][their eq.\,17]{Korolev2003a} we find that the addition of the velocity term has only a very minor effect on the phase relaxation times. Similar holds when including the vertical velocity variance into the updraft term following Santos Guti\'errez and Furtado \cite{SantosGutierrez2024}. Again, the additional 'velocity' term remains so small that it has no significant influence on the phase relaxation time. However, following their approach (without the velocity term, cf. their eq. 12) saturation fluctuations are considered (see our Eqs.\,\ref{eq_dSdt} and \ref{eq_tau_pfluc}), which leads to the inclusion of the inverse of the turbulent mixing time scale. This addition leads to a noticeably shorter phase relaxation time ($\tau_{p\_fluc}$), which is more in line with observed reaction time scales in our measurements. While the traditional microphysical reaction time scales denote the times when the reaction is finished (i.e. complete evaporation of a drop or arrival at relaxed saturation state), the fluctuation aware phase relaxation time is sensitive to small scale variations and makes the almost instantaneous (ongoing) microphysical reaction tangible. Interestingly, if we choose a length scale 10000 times larger than our Taylor microscale for the calculations of mixing times (thus our eddy length scale changes from around 1\,cm to around 100\,m, which is often assumed as an appropriate eddy size in studies using aircraft observations of mixing events), our $\tau_{p\_fluc}$ approaches the classical phase relaxation time. Thus, if the large eddy length scales are considered, $\tau_{p\_fluc}$ will tend towards the classical phase relaxation time, whereas it will tend towards the mixing time scale, if the small scale eddy size is considered as appropriate mixing length scale. With the assumption that saturation fluctuations should be considered for estimating microphysical reaction times, this little mind experiment shows that the choice of eddy length scale has an impact on the outcome, which in turn might change the assumed mixing scenario (homogeneous versus inhomogeneous). \\
As discussed above, in nature eddies of several sizes act simultaneously, and therefore, a range of mixing times or fluctuation aware phase relaxation times need to be considered, respectively. This might lead to homogeneous and inhomogeneous mixing happening at the same point of observation (time and space), depending on the chosen eddy length scale, which in turn is prone to wrong interpretations when only focussing on one eddy length scale. Under this light, it seems more reasonable, to use either the transition length scale \cite{Lehmann2009} or some kind of mixing degree \cite[as e.g. described in][and references therein]{Gao2018,Lim2023} which adds information on the relative weight of homogeneous versus inhomogeneous mixing.\\
While other studies \cite{Chandrakar2018} have found an impact of the aerosol concentrations on mixing, our experiments are run with pure water droplets. Regarding the fast microphysical reaction we observe, we want to note that it should not be confused with the terminology of the ``fast and slow microphysics'' relation \cite[as found by][]{Desai2019,Chandrakar2016,Shaw2023} from measurements in the Pi chamber. Owing to the number concentrations of aerosol particles injected in their studies, many small droplets are found in the ``fast'' regime (when competition for available water vapour is high, and droplet growth by condensation is efficient) and fewer but larger droplets appear in the ``slow'' regime. This translates into the phase relaxation times, which are shorter in the fast regime and longer in the slow regime. The Pi chamber measurements were obtained under steady state conditions, whereas the measurements presented here are obtained in a transient state. ``Fast'' in our case refers to the time needed to observe a microphysical reaction, and is not related to phase relaxation time. Thus, their fast and slow microphysics might still have shown fast microphysical reactions to mixing in both cases.\\
In LACIS-T we can study the small scale eddies from sizes of several centimeters (here 2\,cm) down to the Kolmogorov scale, thus, excluding the influence of larger scale eddies. We observe a clear microphysical reaction to mixing without the presence of any larger scale eddies. This finding stresses that in observations and numerical simulations that are unable to resolve the smaller (cm) scales, it is still important to consider mixing on the unresolved scales \cite[in line with e.g.][]{Abade2025,Zhu2025}. The quick microphysical response, as presented in this study, makes it hard to disentangle, or even undistinguishable, in field observations whether the microphysical reaction observed is resulting from a larger or smaller scale mixing event as several events/eddies are superimposed. The response will always include reaction to all simultaneous mixing events and small scale mixing can therefore not be neglected.  For example, when considering an eddy entraining into a cloud with a length scale of e.g. 100\,m, our results could imply that the small scale eddies acting simultaneously with the entraining eddy might drive the microphysics rather than the larger eddy. It could also be seen as a confirmation of the local versus global mixing as described in \cite{Yeom2023}, where by averaging over larger scales the 'local' (here: small scale) characteristics get eliminated. Field observations often indicate longer mixing timescales in clouds, which are subsequently used in identifying the mixing scenario, however, we hypothesise that this can lead to misrepresentation of the mixing as the observed microphysical reaction can as well be a result from small scale mixing (with smaller mixing timescales). The field observation, however, only sees an average of the results of the small scale mixing over a longer distance. Or in the terminology of \cite{Yeom2023}, the field observations only see the effects of global mixing, but are blind to the local mixing events and can therefore misinterpret their impacts.\\
Our results suggest that when small scale fluctuations provide droplets with a changed saturation condition, the droplets will quickly respond to that. It does not matter whether a mixing event is finished or not, as soon as the mixing creates a non-equilibrium, microphysics can respond. We have to note though that in our experiments, the thermodynamic gradients are rather large (i.e. $\Delta T = 6^\circ$C, maximum velocity difference of 0.64\,m/s over only a few cm). Neither does the microphysical reaction need to be finished before a new mixing event provides yet again changed background conditions. This could imply that the strict interpretations of homogeneous and inhomogeneous mixing in nature may have to be revised \cite[as also pointed out by][]{Yeom2023} as neither mixing nor microphysical reaction (to the mixing) is finished before the other starts, they happen and proceed simultaneously. As stressed in previous studies \cite{Korolev2016,Lim2023}, no functional relationships exist in microphysical parameters or moments in progressive mixing events, such as those found in nature. Taking large and small scale mixing events together, in fact, our measurements may raise the question whether small scale eddies ultimately drive the microphysical reaction. Thus, when observing on larger scales (O(100m)), the observed microphysical signal might rather be an effect of averaging over what the small scale eddies have achieved, due to the fast microphysical reaction. These considerations stress the importance of the subgrid scale for simulations, to account for small scale eddies, and the coupled nature of turbulent mixing and microphysics, in line with e.g. \cite{Grabowski2017,Li2019b,Lim2024,Zhu2025}, who all point out the role of the small scale (fluctuations). \\In summary, our observations have shown a very fast microphysical reaction to small, cm-scale mixing, highlighting the relevance of small scale motions, that remain largely unresolved in observations and LES, in shaping cloud development. However, more measurements are needed to confirm this at a range of different conditions (temperature, humidity, flow speed, size distributions).

\section{Materials and Methods} 
\subsection{Experiment setup}
The experiments shown in this study were carried out in the Turbulent Leipzig Aerosol Cloud Interaction Simulator (LACIS-T) \cite{Niedermeier2020} and the setup, data, and corresponding model simulations are described in detail in \cite{Frey2026}. Therefore, we only repeat briefly the most important features: LACIS-T is a closed loop, moist air, turbulent wind tunnel, comprising two air streams that are mixed at the entrance of the measurement section. The air streams can be controlled separately in terms of temperature (T), humidity, and flow speed. For the experiments here, one stream is set to resemble in-cloud conditions with $T = 10^\circ$C and a dew point ($T_d$) near saturation ($T_d = 9.9^\circ$C to avoid condensation), and the second stream is set to resemble out-of-cloud conditions, with $T = 16^\circ$C and a dew point of $T_d = 5^\circ$C. The mean flow speed in the in-cloud air stream is fixed at 1.31\,m/s, whereas in the second stream it is varied to create an additional shear (1.31\,m/s, 1.0\,m/s, and 0.67\,m/s, respectively). Turbulence is induced by a passive grid roughly 20\,cm above the measurement section. A droplet generator (DG) was installed into the measurement section at about 35\,cm below the top of the measurement section, and sprayed droplets at an angle of about {20\textdegree} to the horizontal into the general air flow which moves downward. Droplet size distributions are observed with a Phase Doppler Anemometer (PDA), which is mounted on a moving frame, allowing measurements at various positions downstream the droplet generator. Simulations were performed with an adapted version of the OpenFOAM computational fluid dynamics model in a Large Eddy Simulation mode, with grid spacings of minimal 1\,mm. 

\subsection{Equations for time scale analysis}
\label{sec_equations}
The time scales used in this study are calculated based on the following equations. The droplet evaporation time scale $\tau_{evap}$ is calculated based on the mean volume radius $r_v$ to account for the whole size distribution \cite{Toelle2014}:
\begin{equation}
\tau_{evap} = \frac{{r_v}^2}{A(1-RH_e)}
\end{equation}
with $RH_e$ the entrained relative humidity and $A \approx 10^{-10}m^2 s^{-1}$.\\
The phase relaxation time is given by \cite{Lim2023}
\begin{equation}\label{eq_tau_phase}
\tau_{phase} = (4 \pi D_v N r_m)^{-1} = B^{-1}
\end{equation}
with $D_v = 2.36 \times 10^{-5} m^2 s^{-1}$ the molecular diffusivity of water vapour, number concentration $N$, and mean droplet radius $r_m$, or more precise following \cite{Korolev2003a}
\begin{equation}\label{eq_tau_phase_prec}
\tau_{phase} = (a_0 u_z + b_w N r_m)^{-1} = (a_0 u_z + B)^{-1}
\end{equation}
with the factors $a_0$ and $b_w$ being dependent on temperature \cite[for full equations see Appendix D of ][]{Korolev2003a}.
\\
To take into account the (initial) saturation state of the system (initial relative humidity $RH_0$, with 1 being 100\%), the saturation time scale \cite{Lu2018} refines the phase relaxation time and is given by:
\begin{equation}
\tau_{satu} = -\tau_{phase}\,ln \frac{-0.005}{RH_0-1}
\end{equation}
The mixing time scales are given by
\begin{equation}
\tau_{mix} = \left(\frac{l^2}{\epsilon}\right)^{1/3} = C^{-1}
\end{equation}
with $l$ the mixing length scale and the dissipation rate $\epsilon$. Here we use two different mixing length scales for calculating the mixing time scale: either the integral length $l_e = \sigma_{w}^{3}/\epsilon$ with $ \sigma_{w}$ the root-mean-square (rms) average of the velocity fluctuations, which we denote by $\tau_{mix\ e}$. Secondly, we calculate $\tau_{mix\ T}$ based on the Taylor microscale $l_T = \sigma_{w} \sqrt{15 \nu / \epsilon}$ with $\nu$ the kinematic viscosity of air. \\
For including the humidity fluctuations into the phase relaxation time, we look at the change of saturation over time (with $S' = S - \bar{S}$ the saturation fluctuation being the deviation from the mean)
\begin{equation}\label{eq_dSdt}
\frac{dS}{dt} = -\frac{S}{\tau_{phase}} - \frac{S'}{\tau_{mix}}
= -(\frac{1}{\tau_{phase}} + \frac{1}{\tau_{mix}})  S + \frac{\bar{S}}{\tau_{mix}}
\end{equation}  
where the last term on the right hand side is a constant (independent of $S$) and $\tau_{phase}$ can either be approximated as in Eq.\,\ref{eq_tau_phase} above, or use the precise Eq.\,\ref{eq_tau_phase_prec}. With this, the fluctuation aware phase relaxation time becomes
\begin{equation}\label{eq_tau_pfluc}
\tau_{p\_fluc} = (\frac{1}{\tau_{phase}} + \frac{1}{\tau_{mix}})^{-1} = (a_0 u_z + B + C)^{-1}
\end{equation}
if eq.\,\ref{eq_tau_phase_prec} is used for the phase relaxation time \cite[which is equal to eq. 25 of ][]{SantosGutierrez2024}, if eq.\,\ref{eq_tau_phase} is used, the right hand term becomes $(B + C)^{-1}$

\subsection*{Data availability}
The data used in this study is archived at the Eurochamp Data Centre under the following DOIs: \href{https://doi.org/10.25326/CATS-D655}{doi.org/10.25326/CATS-D655}, \href{https://doi.org/10.25326/T0TG-VV79}{doi.org/10.25326/T0TG-VV79}, \href{https://doi.org/10.25326/1F17-VZ46}{doi.org/10.25326/1F17-VZ46}

\subsection*{Author contributions}
Experiment design was performed by WF, with discussion involving all authors. The experiments were carried out by WF, DN, and SiS. All authors contributed to discussion of the experiments and writing of the manuscript. Model simulations were run by WF with the help of SiS.

\subsection*{Acknowledgements}
WF and the `Solving The Entrainment Puzzle' (STEP) project, for which these data have been obtained, have received funding from the European Union's Horizon 2020 research and innovation programme under the Marie Sk{\l}odowska-Curie grant agreement No 835305. Model simulations have been performed on the HPC cluster taurus at the Center for Information Services and High Performance Computing (ZIH) in Dresden, Germany. We like to acknowledge Frank Stratmann for helpful discussions throughout the project. WF acknowledges the contribution of the Sector Plan Earth and Environmental Sciences of Wageningen University funded by the Dutch Ministry of Education, Culture, and Science. We like to thank Olaf Straub, Thomas Conrath, and the TROPOS building services for technical support with LACIS-T.

\bibliographystyle{plain}
\bibliography{STEP_Arxiv}

\end{document}